\documentclass[10pt,twocolumn,letterpaper]{article}

\usepackage[pagenumbers]{cvpr}

\usepackage{microtype}

\usepackage{xspace}
\newcommand{\paper}{\mbox{REMAIN}\xspace}

\usepackage{booktabs}
\usepackage{enumitem}
\definecolor{oursrow}{HTML}{DCE8F6}
\makeatletter
\newcommand{\oursrow}{\noalign{\begingroup\color{oursrow}\hrule\@height\ht\@arstrutbox\@depth\dp\@arstrutbox\endgroup
  \vskip-\dimexpr\ht\@arstrutbox+\dp\@arstrutbox\relax}}
\makeatother

\usepackage{svg}  

\usepackage{pgfplots}
\pgfplotsset{compat=1.18}
\IfFileExists{OT1Inter-LF.fd}{\newcommand{\figfont}{\fontfamily{Inter-LF}\selectfont}}
  {\newcommand{\figfont}{\sffamily}\PackageWarningNoLine{figfont}{Inter undefined: TeX Live package inter missing, so the figures use the template's sans}}
\usepgfplotslibrary{groupplots}
\definecolor{cOurs}{HTML}{0F4D92}
\definecolor{cFlux}{HTML}{767676}
\definecolor{cSlow}{HTML}{3775BA}
\definecolor{cSimple}{HTML}{B64342}
\definecolor{cWin}{HTML}{C55A11}   
\definecolor{cvprblue}{rgb}{0.21,0.49,0.74}
\definecolor{blue}{rgb}{0,0,0}
\usepackage[pagebackref,breaklinks,colorlinks,allcolors=cvprblue]{hyperref}

\def\confName{CVPR}
\def\confYear{2027}

\title{REMAIN: Remembering Past the Context in Streaming Egocentric Video}

\author{{\small An-Kai Chen$^{1}$ \quad Yi-Chun Chang$^{1}$ \quad Cheng-Han Chiang$^{1}$ \quad Chi-Wei Lee$^{1}$ \quad Wingwa Fu$^{2}$ \quad Po-Chih Kuo$^{1}$ \quad Shang-Hong Lai$^{1}$}\\
{\small $^{1}$National Tsing Hua University \quad $^{2}$Tohoku University}
}

\begin{document}
\twocolumn[{\renewcommand\twocolumn[1][]{#1}\maketitle
\begin{center}
\centering
\begin{minipage}[b]{0.6465\textwidth}\includegraphics[width=\linewidth]{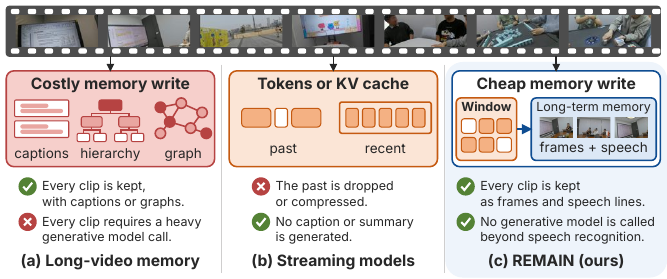}\end{minipage}\hfill
\begin{minipage}[b]{0.34\textwidth}\centering\begin{tikzpicture}[font=\figfont\fontsize{6.5}{7.5}\selectfont]
\begin{axis}[
  scale only axis, width=126pt, height=86pt,
  xmin=-0.85, xmax=1.95, ymin=34, ymax=68,
  xtick={-0.6,0,0.4771,1,1.5229}, xticklabels={0,5\,min,15\,min,50\,min,2.8\,h},
  ytick={35,40,45,50,55,60},
  xlabel={Time since the evidence ended}, ylabel={Accuracy (\%)},
  xlabel style={yshift=2pt}, ylabel style={yshift=-4pt},
  tick label style={font=\figfont\fontsize{6.5}{7.5}\selectfont}, /pgf/number format/assume math mode=true,
  ymajorgrids, grid style={black!10, line width=0.3pt},
  axis line style={black!45}, tick style={black!45}, tick align=outside, xtick pos=bottom, ytick pos=left,
  every axis plot/.append style={line width=1pt, mark size=1.7pt},
  error bars/y dir=both, error bars/y explicit,
  error bars/error bar style={line width=0.5pt},
  error bars/error mark options={rotate=90, mark size=1.3pt, line width=0.5pt},
  legend style={font=\figfont\fontsize{6}{7}\selectfont, draw=none, fill=white, fill opacity=0.85,
    text opacity=1, at={(0.99,0.99)}, anchor=north east, row sep=-2pt, inner sep=1pt, nodes={inner sep=1pt}},
  legend cell align=left, legend image code/.code={\draw[mark repeat=2, mark phase=2, #1] plot coordinates {(0cm,0cm) (0.18cm,0cm) (0.36cm,0cm)};},
  x filter/.expression={\thisrow{delay}==0 ? -0.6 : log10(max(\thisrow{delay},1)/300)},
  clip=false,
]
\fill[cWin!10] (axis cs:-0.85,34) rectangle (axis cs:-0.3,68);
\draw[black!40, dashed, line width=0.4pt] (axis cs:-0.3,34) -- (axis cs:-0.3,68);
\node[anchor=south, text=cWin!80!black, align=center, font=\figfont\fontsize{6}{6.5}\selectfont] at (axis cs:-0.575,34.6) {in\\context};
\addplot[cOurs, mark=*, skip coords between index={2}{3}] table[x=delay, y=ours, y error plus expr=\thisrow{ours_hi}-\thisrow{ours}, y error minus expr=\thisrow{ours}-\thisrow{ours_lo}] {figures/delay.dat};
\addlegendentry{REMAIN} \addplot[cWin, mark=square*, skip coords between index={2}{3}] table[x=delay, y=flux, y error plus expr=\thisrow{flux_hi}-\thisrow{flux}, y error minus expr=\thisrow{flux}-\thisrow{flux_lo}] {figures/delay.dat};
\addlegendentry{FluxMem (window only)}
\addplot[cSimple, dashed, mark=triangle*, mark size=2pt, mark options={solid, fill=white}, error bars/error bar style={solid, line width=0.5pt}, skip coords between index={2}{3}, x filter/.expression={(\thisrow{delay}==0 ? -0.6 : log10(max(\thisrow{delay},1)/300)) + 0.035}] table[x=delay, y=hermes, y error plus expr=\thisrow{hermes_hi}-\thisrow{hermes}, y error minus expr=\thisrow{hermes}-\thisrow{hermes_lo}] {figures/delay.dat};
\addlegendentry{HERMES}
\draw[<->, >=stealth, black!70, line width=0.5pt] (axis cs:1.66,38.1) -- (axis cs:1.66,50.9);
\node[anchor=east, font=\figfont\bfseries\fontsize{6.5}{7.5}\selectfont, text=cOurs] at (axis cs:1.64,44.5) {+13.3};
\end{axis}
\end{tikzpicture}
 \\[1pt]
{\figfont\bfseries\fontsize{7.5}{9}\selectfont (d) Accuracy past the {context}}\par\vspace{5pt}\end{minipage}

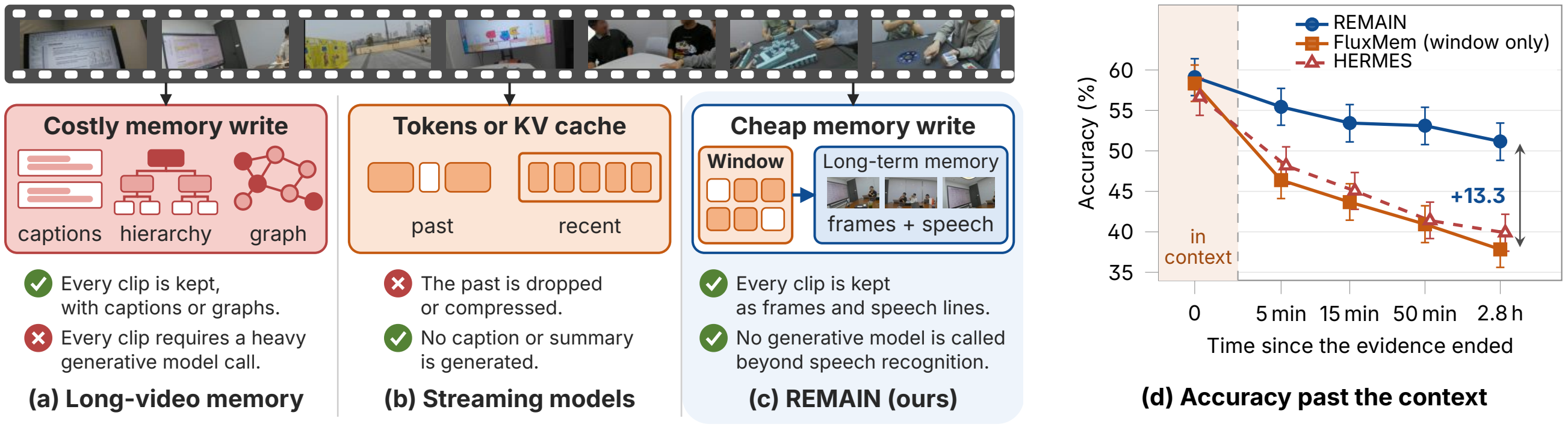
\captionof{figure}{{\textbf{Remembering past the context.}
{\color{blue}(a)--(c) Three ways to remember a stream, judged on the past beyond the context window (top row) and on the memory write (bottom row).}
(a) Long-video memory systems keep every clip with captions, summaries or graphs, {\color{blue}written by a generative model for each clip}.
(b) Streaming video models that keep visual tokens or a key-value cache write no caption but drop or compress the past.
(c) \paper keeps raw frames and speech lines in a long-term memory written with no generative model beyond speech recognition, and reads the clips a question retrieves with its streaming window in one call.
(d) Once the evidence has left the window, \paper{, ranked by speech alone,} stays above FluxMem on 1,800 TeleEgo test questions with 10,000\,s left, by 13.3 points 2.8\,h later, and above HERMES at every delay (95\% intervals).
{HERMES's points past {\color{blue}300\,s} come from a second pass that the added asks also steer.}
}}
\label{fig:paradigm}
\end{center}
}]
\begin{abstract}
{

{Streaming video understanding faces a fundamental trade-off between memory efficiency and long-horizon retention. Existing streaming models discard or compress distant history, losing context from hours earlier, whereas long-video memory systems preserve it by captioning every clip with a generative model regardless of query demand.
We introduce \paper, which pairs a local streaming window with a caption-free long-term memory. Instead of captions, \paper\ indexes past clips by two complementary keys, speech and frames, and reads the retrieved clips with the current window in one model call. By bypassing dense captioning during ingestion, \paper\ writes memory continuously at low cost while remaining ready to answer a query at any moment.
On TeleEgo's multi-hour egocentric streams, \paper\ preserves accuracy on queries whose evidence lies within the window, and improves accuracy by 9.1 points once the evidence falls outside it. On EgoLifeQA's week-long stream, with every setting carried over from TeleEgo, it improves accuracy over the window alone by 7.2 points. With speech recognition as a front end shared by every method, writing the memory takes 84 to 94\% less GPU time than captioning every clip.}
These findings demonstrate that, given transcribed speech, multi-hour egocentric streams can be indexed cheaply and interpreted strictly on demand.
Code and the evaluation protocol will be released.
}
\end{abstract}
 \section{Introduction}
\label{sec:intro}

{An assistant or robot perceiving the world through an egocentric camera receives a single continuous visual stream. Answering queries across different temporal horizons (what is happening now, what just occurred, and what happened hours ago) requires a memory that is written online, reaches hours back, and incurs minimal write cost per hour of video. Real-world egocentric streams frequently exceed ten hours~\cite{teleego}, whereas existing streaming video benchmarks typically evaluate durations ranging from minutes to a few hours~\cite{ovobench,mukv,salmonns}.

Streaming video models answer {\color{blue}questions} as the video plays, {\color{blue}using} a memory of the stream held for the language model~\cite{videollmonline,flashvstream,fluxmem}.
Because the stream never ends while the model's context {\color{blue}length} is fixed, most of them bound this memory.
{\color{blue}Whole-stream models compress the past into visual memories~\cite{flashvstream,videostreaming}, event memories~\cite{streamforest}, event summaries that a multimodal LLM writes~\cite{oasis}, or a fixed-budget key-value (KV) cache~\cite{hermes}.}
{\color{blue}Windowed models such as FluxMem~\cite{fluxmem} keep the last few minutes as their context window and drop what leaves it.}
On TeleEgo~\cite{teleego}, {\color{blue}FluxMem correctly answers 57.4\% of the test questions asked when their evidence ends} {(\emph{in context}).}
{\color{blue}Its accuracy is} 44.8\% {\color{blue}(\cref{tab:main})} when the same questions are asked 300\,s later, after the evidence has left its context window ({\emph{outside context}}).

Other systems keep the whole past, but run a large model on {\color{blue}all of it}.
Long-video memory systems caption every clip~\cite{merit,llovi} or build memory graphs and hierarchies from the clips~\cite{m3agent,egolife,worldmm} {\color{blue}for a language model to read or search later.}
{\color{blue}Either way, a generative model runs on every clip at write time, whether or not a question ever needs that clip.}
Streaming models that keep the language model's internal KV cache of every frame~\cite{rekv} likewise run the language model over every frame as it is stored.

A {\color{blue}system} that keeps the distant past cheaply faces three challenges.
First, it must store every clip without a generative model, yet keep enough to answer questions it cannot foresee.
Second, it must find the right clip when a question arrives, without captions to search.
Third, it must read the retrieved past with the window, since a question may need either.

In this paper, we present \paper (Retrieval-augmented Egocentric Memory for Answering beyond the INput context), which keeps a streaming window and adds a caption-free long-term memory (\cref{fig:paradigm}{\color{blue}(c)}).
{\color{blue}For the first challenge, \emph{pruning-coupled selection} picks six frames of each 30-s clip by the window's own token-pruning rule, with no other model.
The \emph{caption-free index} keeps these frames and the clip's speech lines, each under a frozen-encoder key.}

{For the second, \emph{clip-to-frame retrieval} ranks past clips by {\color{blue}a mix of how well their speech and frame keys match the question, with weight $w$ on speech}.
The two keys complement each other{\color{blue}: the speech key ranks clips that carry speech, and only} the frame key can find {\color{blue}those} that carry {\color{blue}none} (retrieval only, \cref{fig:keymix}).
Within each retrieved clip, the frame key {\color{blue}also} picks the frames that best match the question.
{\color{blue}We set $w{=}0.9$, chosen by the retrieval hit rate on TeleEgo's development questions; on a stream without speech, the mix reduces to the frame key.}
{\color{blue}For the third, the \emph{joint read} answers from the best-matching frames, the clips' speech lines and FluxMem's window in one model call} (\cref{fig:overview}).}

On TeleEgo{\color{blue}, with clips ranked by speech alone,} the two memories divide the work.
{In context,} removing the window {\color{blue}costs 11.6 points.}
{\color{blue}Once the evidence has left the window, \paper scores higher than the window alone} for hours (\cref{fig:paradigm}{\color{blue}(d)}).
{{\color{blue}As a ranking key, speech lines lead to more accurate answers outside context than captions} written from frames alone.}

Our contributions are {threefold}.}
\begin{itemize}
\item {We propose \paper, which keeps an efficient caption-free long-term memory beside a training-free streaming window, retrieves past clips by their speech {and frames}, and reads them with the window in one call.
{\color{blue}Aside from speech recognition}, {\color{blue}its memory is written with no captioning or other decoding, using} {\color{blue}84 to 94\%} less GPU time than captioning every clip.}
\item {We introduce an evaluation of streaming memory at the time scale of hours, adapted from {\color{blue}the} Memory Persistence Time protocol {\color{blue}of TeleEgo, whose streams run more than ten hours per wearer.}
{\color{blue}Every} test question is asked in context and again outside context at fixed delays of {\color{blue}300\,s to 2.8\,h}.}
\item {We show that on TeleEgo's multi-hour egocentric streams, \paper raises accuracy over {\color{blue}the} window alone by {9.1} points {\color{blue}outside context}, and{\color{blue}, with clips ranked by speech alone,} by 13.3 points 2.8\,h later, {\color{blue}while matching it in context}{\color{blue}. On EgoLifeQA's week-long stream, it raises accuracy over the window alone by 7.2 points}.
{On TeleEgo, speech} carries most of {\color{blue}the gain outside context with clips ranked by speech alone}, and the retrieved frames add to it and still help when no speech is present.}
\end{itemize}
 \section{Related Work}
\label{sec:related}

{\Cref{fig:paradigm} contrasts long-video memory systems (a) and streaming video models (b) with {\color{blue}\paper} (c).

\paragraph{Streaming video understanding.}
Streaming video models answer while the video plays and see only its past.
Early models learn when to respond~\cite{videollmonline,dispider,lionfs}; later ones bound what the language model reads, by pruning or merging tokens that repeat across adjacent frames~\cite{fluxmem,timechatonline,videochatonline} or by compressing its {KV cache} to a fixed budget~\cite{hermes,infinipotv}.
Others keep a memory of the whole stream, as condensed frame features or memory tokens~\cite{flashvstream,videostreaming,moviechat,malmm} or as KV caches retrieved per question~\cite{rekv,mukv}.
Over a wearer's stream of more than ten hours~\cite{teleego}, a bounded memory must drop or compress most of the past, {\color{blue}whereas a whole-stream KV cache grows with the stream and requires running the language model over every frame}.
Our long-term memory keeps every clip of such a stream outside the language model, {\color{blue}beside} our streaming window{\color{blue},} FluxMem~\cite{fluxmem}.

\paragraph{Memory for long and egocentric video.}
Long-video memory systems {\color{blue}reach back hours to days} by turning the video into text as it is stored {\color{blue}and then retrieving from this text for each question. They} caption every clip~\cite{merit,llovi,goldfish}, summarise clips into hierarchies~\cite{egolife,worldmm}, or extract entity graphs and attributes~\cite{m3agent,egomemory}.
{\color{blue}Several of them also keep speech in captions~\cite{merit,egolife}, in a dialogue key~\cite{merit}, or as speech-recognition {\color{blue}text} beside the captions~\cite{videoragkdd,hippomm}.}
Robots and wearable assistants keep such {\color{blue}text} memories of their own streams~\cite{remembr,m3agent,egolife}.
{\color{blue}Each system above} runs a generative model on every clip at write time{\color{blue}, whereas our} long-term memory keeps every clip without writing a caption.

\paragraph{Long-term memory beside a {\color{blue}streaming} window.}
The systems closest to ours keep a long-term memory beside a window of recent frames~\cite{streamchat,streamforest,oasis,dhsm,chen2026reactvau,wen2026eventmemagent}.
Most write the distant past as text, {\color{blue}with a multimodal LLM captioning or summarising each chunk, event or selected segment}~\cite{streamchat,oasis,dhsm,wen2026eventmemagent}; others merge it into a bounded set of tokens that the language model reads~\cite{streamforest}.
Text memories run a generative model {\color{blue}at write time}, and bounded token memories lose detail as the stream grows.
{\color{blue}Our long-term memory} keeps raw frames and speech lines, which {\color{blue}are interpreted} only when a question retrieves them (\cref{fig:paradigm}{\color{blue}(c)}).

\paragraph{Deferring computation to query time.}
Video analytics systems index video with cheap models {\color{blue}at write time} and run expensive ones only at query time~\cite{focus,irag}{\color{blue}. Likewise,} offline long-video methods choose per question which frames, captions or tool outputs to read~\cite{videoagent,videotree,avp,cfd,videorag,aks}.
{\color{blue}One of them~\cite{videorag} writes no captions and retrieves speech-recognition text for each question.}
{\color{blue}Yet all of them read a video stored in full before the question arrives.}
{\color{blue}MERIT~\cite{merit}, which inspired our design, retrieves clips per question by text keys and reads their frames only when answering.}
We apply the same {\color{blue}deferral} to a causal stream, in which the retrieved past must be read {\color{blue}with the window} in one call.

}
 \section{Method}
\label{sec:method}
\begin{figure*}[t]
\centering
\includegraphics[width=\textwidth]{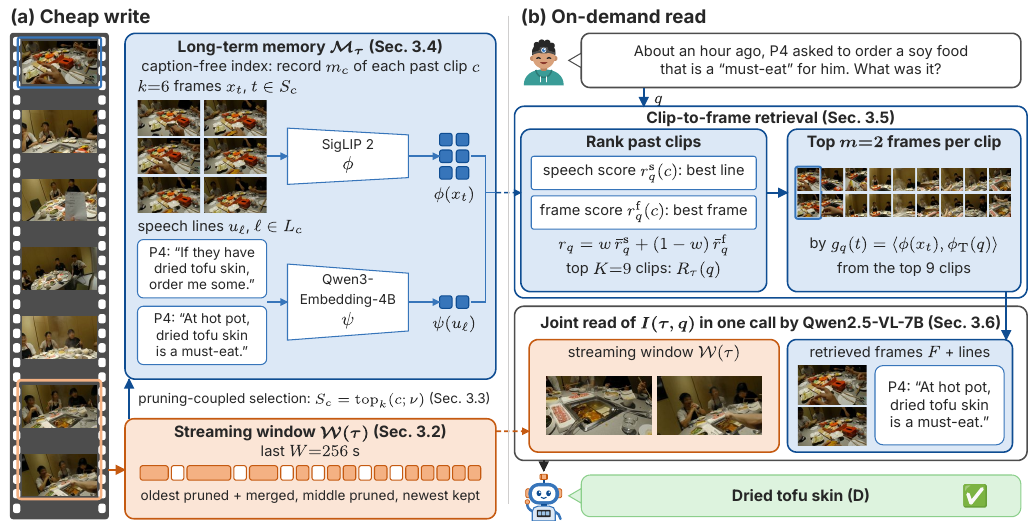}
\caption{\textbf{The {streaming} window and the long-term memory.}
(a) Cheap write.
{The stream runs from top to bottom.}
{The window's pruning rule picks six frames of each past clip, {\color{blue}and} the long-term memory stores {\color{blue}them} with the clip's speech lines under frozen-encoder keys, with no captions {\color{blue}(write costs in \cref{fig:writecost})}.}
(b) On-demand read.
{\color{blue}Clip-to-frame retrieval ranks past clips by the key mix of speech and frame scores and keeps, from each of the top nine, the two frames closest to the question.
The joint read answers from the frames, the clips' speech lines and the window.}
{{\color{blue}The example (TeleEgo test question P2-537, translated and shortened) is answered from the outlined clip}.}}
\label{fig:overview}
\end{figure*}
{{\color{blue}\paper} keeps a \emph{streaming window} and a \emph{long-term memory} of one wearer's stream (\cref{fig:overview}).
{\color{blue}Inside the model's context, the window holds the recent past in detail.
Outside it, the long-term memory holds every older clip.}
{The long-term memory works in four steps: \emph{pruning-coupled selection} (\cref{sec:select}) chooses the frames {\color{blue}to keep}, a \emph{caption-free index} (\cref{sec:index}) stores {\color{blue}these frames} with the speech lines, \emph{clip-to-frame retrieval} (\cref{sec:retrieve}) finds the clips and frames that match a question, and a one-call \emph{joint read} (\cref{sec:read}) reads {\color{blue}the retrieved past} with the window.}

\subsection{Problem setup}
\label{sec:stream}
{We treat one wearer's recordings as a single stream {\color{blue}indexed by} recording seconds, with frames $x_t$ and {\color{blue}speech lines} $\ell=(a_\ell,u_\ell)$, each line with its start time $a_\ell$ and its speaker-tagged text $u_\ell$.
A question with text $q$, without its options, is asked at second $\tau$, so its answer may use only the frames before {\color{blue}$\tau$. Of these,} the streaming window keeps the last $W$ seconds, $\mathcal{W}(\tau)=\{t:\max(0,\tau-W)\le t<\tau\}$.
Each recording is cut into consecutive clips $c=\{s_c,\dots,e_c-1\}$ of fixed length{\color{blue}, which are the units} the long-term memory stores and retrieves.}
A vision-language model (VLM), the \emph{reader}, answers {\color{blue}$q$} from the window and the long-term memory together,
\begin{equation}
\hat y=\mathrm{VLM}\bigl(I(\tau,q)\bigr),\qquad \mathcal{M}_\tau=\{\,m_c : e_c\le\tau-W\,\},
\label{eq:problem}
\end{equation}
where $\mathcal{M}_\tau$ holds the records $m_c$ (\cref{eq:record}) of the clips that have left the window{\color{blue},} and the input $I$ (\cref{eq:input}) joins the window with the clips retrieved from $\mathcal{M}_\tau$.
For a set $A$ and a score $f$, $\mathrm{top}_k(A;f)$ {\color{blue}denotes} the $\min(k,|A|)$ elements of $A$ with the largest $f$, ties going to the {\color{blue}one earlier in time}.

\subsection{Streaming window}
\label{sec:fast}
A question about the present needs the recent frames in detail, while older {\color{blue}frames} can be thinned.
{\color{blue}Our window is FluxMem~\cite{fluxmem}, run from its released code (settings in \cref{sec:setup}), so that \paper differs from FluxMem in \cref{tab:main} only by what the long-term memory adds.}
{\color{blue}For each question,} the reader's vision encoder turns the frames of $\mathcal{W}(\tau)$ into \emph{temporal grids} of two consecutive frames.
{Except in the newest grids, FluxMem's Temporal Adjacency Selection (TAS, Eq.~(S1)) keeps only the tokens that {\color{blue}differ} from an adjacent grid{\color{blue}, and}
FluxMem also merges similar tokens in the oldest grids.}

\subsection{Pruning-coupled selection}
\label{sec:select}
The long-term memory stores only a few frames of each clip, and {\color{blue}no other model should be needed to choose them}.
{We reuse the window's pruning rule {\color{blue}to measure} how much each grid changes.
Let $\mathcal{P}_j$ be the tokens of grid $j$ that TAS keeps {\color{blue}because they differ} from an adjacent grid.}
Grid $j$ holds seconds $2j$ and $2j{+}1$, and both {\color{blue}share the grid's} \emph{novelty} {\color{blue}$\nu_j$, the number of its tokens that TAS keeps},
\begin{equation}
\nu_j=|\mathcal{P}_j|,\qquad \nu(t)=\nu_{\lfloor t/2\rfloor}{.}
\label{eq:novelty}
\end{equation}
{{\color{blue}We store the frames of each clip's} $k$ most novel seconds, $S_c=\mathrm{top}_k(c;\nu)$, usually in adjacent pairs.}
Since TAS on grid $j$ reads only grids $j\pm1$ and the encoder attends within a grid, $\nu(t)$ depends on $x_{t-3},\dots,x_{t+3}$ alone{\color{blue}. Hence} a clip's frames can be chosen three seconds after it ends.

\subsection{Caption-free index}
\label{sec:index}
{\color{blue}Caption-based memory systems run} a generative model on every clip and {\color{blue}fix} a description before any question is known.
The long-term memory instead stores {\color{blue}each clip's bounds, selected frames and the lines that start in the clip, with a frozen-encoder key for each frame and line},
\begin{equation}
\begin{aligned}
m_c&=\bigl(s_c,\,e_c,\,\{(x_t,\phi(x_t))\}_{t\in S_c},\,\{(\ell,\psi(u_\ell))\}_{\ell\in L_c}\bigr),\\
L_c&=\{\,\ell : s_c\le a_\ell<e_c\,\},
\end{aligned}
\label{eq:record}
\end{equation}
where $\phi$ is an image encoder and $\psi$ a text encoder, both with unit-normalised outputs{\color{blue}.}
A frame outside $S_c$ {\color{blue}is not in $m_c$, so} the reader never sees it once it has left the window.
The keys address the stored frames and lines and do not summarise them, so a record's write cost {\color{blue}has no text-generation term: $C_{\mathrm{write}}(c)=|S_c|\,C_\phi+\sum_{\ell\in L_c}C_\psi(u_\ell)$, where $C_\phi$ and $C_\psi(u)$ are the costs of a frame key and a line key}.

\subsection{Clip-to-frame retrieval}
\label{sec:retrieve}
{A record holds two kinds of keys (\cref{eq:record}), and a past clip can be ranked by either or by both.
{\color{blue}For a question $q$ at time $\tau$, we rank the candidates $\mathcal{C}(\tau)=\{c:m_c\in\mathcal{M}_\tau\}$, every clip in the long-term memory.}
A question and a speech line are both text, so a clip's \emph{speech score} {\color{blue}$r^{\mathrm{s}}_q(c)$} is {\color{blue}that of} its best line (MaxSim, as MERIT scores its keys~\cite{merit}).
{\color{blue}A clip's \emph{frame score} $r^{\mathrm{f}}_q(c)$ is that of its best frame, where $g_q(t)$ scores frame $x_t$ against the question through $\phi_{\mathrm{T}}$, the text encoder trained with $\phi$.
We z-score the frame score over the candidates and the speech score over the candidates with lines, marking z-scores with a bar. A clip without lines takes the lowest speech z-score.
A weight $w\in[0,1]$ mixes the two:}
\begin{equation}
\begin{aligned}
r^{\mathrm{s}}_q(c)&=\max_{\ell\in L_c}\,\langle\psi(q),\psi(u_\ell)\rangle,\\
r^{\mathrm{f}}_q(c)&=\max_{t\in S_c}\,g_q(t),\qquad g_q(t)=\langle\phi(x_t),\phi_{\mathrm{T}}(q)\rangle,\\
r_q(c)&=w\,\bar r^{\mathrm{s}}_q(c)+(1-w)\,\bar r^{\mathrm{f}}_q(c).
\end{aligned}
\label{eq:score}
\end{equation}
{\color{blue}The weight $w$ sets how much speech counts in the ranking, and for $w<1$ the frame score also ranks the clips without lines.}
{We set $w{=}0.9$, chosen by {\color{blue}the retrieval hit rate} on TeleEgo's development questions.}
{\color{blue}On OVO-Bench, the pipeline runs no speech recognition, so no clip has a line and the mix reduces to the frame score.}
The long-term memory returns the $K$ best {\color{blue}clips}, $R_\tau(q)=\mathrm{top}_K(\mathcal{C}(\tau);r_q)$.}
From each retrieved clip the reader receives its lines $L_c$ and the $m$ stored frames closest to the question, $F_c=\mathrm{top}_m(S_c;g_q)${\color{blue}, as in} the BIN strategy of AKS~\cite{aks} with the clips as bins.

\begin{table*}[t]
\centering
\caption{\textbf{{\color{blue}Results on} TeleEgo test.}
Accuracy (\%) by category (Memory, Understanding, Cross-Memory Reasoning) {\color{blue}in context, when the evidence ends in the 256-s window, and outside context, 300\,s later, after it has left the window}.
Rows follow the designs of \cref{fig:paradigm}.
{{\color{blue}Each long-term memory's write} cost is in \cref{fig:writecost}.}
{Table~S2 describes each baseline{\color{blue}. Bold marks each column's highest accuracy}.}}
\label{tab:main}
\small
\setlength{\tabcolsep}{3.5pt}
\begin{tabular*}{\textwidth}{@{}l@{\extracolsep{\fill}} l c c c c c c c c@{}}
\toprule
 & & \multicolumn{4}{c}{{\color{blue}in context}} & \multicolumn{4}{c}{\makebox[0pt]{\color{blue}outside context}} \\
\cmidrule(lr){3-6}\cmidrule(lr){7-10}
Method & {reader} & Mem. & Und. & Cross & All & Mem. & Und. & Cross & All \\
\midrule
\multicolumn{10}{@{}l}{\emph{(a) Long-video memory: expensive memory write (shares our window)}} \\
MERIT setup~\cite{merit} & {Qwen2.5-VL-7B} & 51.3 & \textbf{70.7} & 53.5 & 56.9 & 44.0 & 60.9 & 45.2 & 48.8 \\
\midrule
\multicolumn{10}{@{}l}{\emph{(b) Streaming video models: a window or a compressed whole stream}} \\
SimpleStream setup~\cite{simplestream} & {Qwen2.5-VL-7B} & 44.3 & 58.7 & 45.7 & 48.4 & 36.1 & 49.4 & 37.7 & 39.9 \\
FluxMem~\cite{fluxmem} & {Qwen2.5-VL-7B} & \textbf{52.0} & 69.9 & \textbf{57.4} & \textbf{57.4} & 40.5 & 54.7 & 44.7 & 44.8 \\
HERMES~\cite{hermes} & {Qwen2.5-VL-7B} & 48.1 & 67.3 & 53.0 & 53.9 & 41.6 & 56.8 & 47.4 & 46.3 \\
{OASIS~\cite{oasis}} & {Qwen2.5-VL-7B} & {29.9} & {38.2} & {32.2} & {32.4} & {25.9} & {33.6} & {28.1} & {28.2} \\
{video-SALMONN S~\cite{salmonns}} & {Qwen3-VL-8B, its own} & \multicolumn{8}{c}{\makebox[0pt]{\emph{N/A; see Table~S9}}} \\
\midrule
\multicolumn{10}{@{}l}{\emph{(c) Window and long-term memory (ours): cheap memory write}} \\
\oursrow\textbf{Ours} & {Qwen2.5-VL-7B} & {51.9} & {\textbf{70.7}} & {55.2} & {\textbf{57.4}} & {\textbf{48.5}} & {\textbf{67.3}} & \textbf{50.9} & {\textbf{53.9}} \\
\bottomrule
\end{tabular*}
\end{table*}

\subsection{Joint read}
\label{sec:read}
A question may need the present, the past or both, so {\color{blue}the reader} receives the retrieved past and the window {\color{blue}in one call} and weighs them itself.
With $F=\bigcup_{c\in R_\tau(q)}F_c$ in time order, the input is
\begin{equation}
\begin{aligned}
I(\tau,q)=\bigl[\,&y_{\mathrm{sys}},\ y_{\mathrm{head}},\ (\mathrm{img}(x_t))_{t\in F},\\
&\mathrm{vid}\bigl((x_t)_{t\in\mathcal{W}(\tau)}\bigr),\ y_q\,\bigr],
\end{aligned}
\label{eq:input}
\end{equation}
where $\mathrm{img}$ passes a frame as a separate image, {\color{blue}$\mathrm{vid}$ passes the window as one video, and $y_q$ is the question prompt with the options.
The system message $y_{\mathrm{sys}}$ is the one the benchmark gives or, if it gives none, the chat template's default.}
The text $y_{\mathrm{head}}$ gives the wall-clock time of each image and of the window's last frame, the retrieved clips' lines with their times, and the window's lines {\color{blue}($\tau-W\le a_\ell<\tau$)}.
FluxMem's pruning acts on the window's video tokens only, so the retrieved {\color{blue}frames keep all their tokens}.
{\color{blue}When $\mathcal{C}(\tau)$ is empty}, the input equals that of FluxMem.

\paragraph{Causality.}
The system message is fixed for each recording{\color{blue}.
On TeleEgo,} a window line that starts before $\tau$ is read in full, even if it crosses $\tau$.
A retrieved clip ended at least $W$ {\color{blue}seconds} before $\tau$, and {\color{blue}its record uses data past the clip's end} only through $\nu${\color{blue}, up to three frames ahead,} and through {\color{blue}$L_c$}.
}

 \section{Experiments}
\label{sec:experiments}

\subsection{Setup}
\label{sec:setup}
\begin{figure*}[t]
\centering
\includegraphics[width=\linewidth]{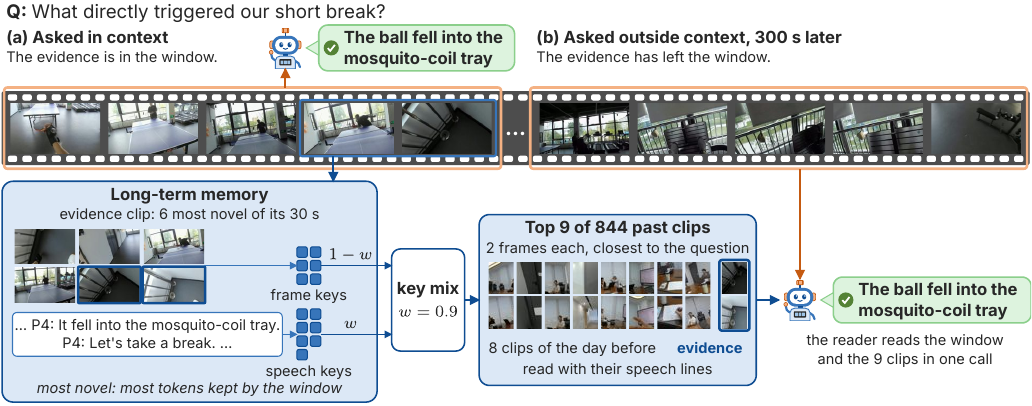}
\caption{{\textbf{Qualitative results of \paper on a TeleEgo test question asked twice.}
The {\color{blue}filmstrip} shows the stream with the window {\color{blue}(orange) when the question is asked (a) in context and (b) outside context, 300\,s later}.
{\color{blue}In (b), the long-term memory (blue) returns the evidence clip, stored as its six most novel seconds and ranked by the key mix among the nine clips read}{.
The reader {\color{blue}(robot)} reads the clip's lines and its two frames closest to the question {\color{blue}(thick outlines)}.}
{We translated and shortened the Chinese text.}}}
\label{fig:qualitative}
\end{figure*}
\paragraph{Benchmarks.}
Egocentric memory benchmarks ask about a wearer's past within one recorded video~\cite{ego4d,hourvideo} or across a week of recording~\cite{egolife}, whereas online benchmarks ask questions as the video plays, minutes into each video~\cite{ovobench}.
Our main benchmark, TeleEgo~\cite{teleego}, holds five wearers' egocentric streams of 71.9\,h in all and places time-stamped evidence inside and far outside a streaming window.
We score it with its official prompt, parser and scorer, and report EgoLifeQA~\cite{egolife} in \cref{sec:egolife} and OVO-Bench~\cite{ovobench} in the supplementary material.
{Its {\color{blue}speech lines}, mostly in Chinese, were {\color{blue}transcribed} automatically, verified by hand and tagged with speakers.
Language models drafted {\color{blue}the questions in Chinese} from {\color{blue}these lines and its narrations}~\cite{teleego}.}
{The official accuracy {\color{blue}excludes} the open-ended questions{\color{blue}, which we score with TeleEgo's GPT-4o judge (Sec.~S7)}.}
{\color{blue}Hashing} each question's identifier {\color{blue}assigns} about 20\% of the official set {\color{blue}to a development split with 564 scored questions and the rest to a test split with 2,258, so both splits share the five streams}.

\paragraph{{\color{blue}Evaluation protocol.}}
{\color{blue}Each question is asked when its evidence ends and again after the evidence has left the window.}
As in TeleEgo's evaluation, a question is asked {\color{blue}in context,} at the first whole second $\tau$ at or after its evidence ends.
{\color{blue}Whatever its first answer, we ask it again outside context, 300\,s of stream time later, when the 256-s window, the reader's context of the stream, holds no evidence frame or speech line.}
{For 591 of the 2,258 questions, TeleEgo's evidence span is longer than the 256-s window, {\color{blue}which holds only the span's last 256\,s at the first ask}.}
{\color{blue}Outside context, we skip asks past the stream's end}, leaving 2,231 test questions.
Unlike TeleEgo's Memory Persistence Time protocol, which re-asks only correctly answered questions every 60\,s, the {Delayed Context Retrieval (DCR) Sweep} ({\cref{fig:paradigm}(d)}) {\color{blue}also asks} every question at fixed delays, up to 10,000\,s.

{\paragraph{{\color{blue}Reader and inputs.}}
{Unless stated {\color{blue}otherwise}, every} row {\color{blue}but video-SALMONN~S} reads TeleEgo's verified {\color{blue}speech lines} and the same stored 1-fps frames, each capped at $256{\times}28{\times}28$ pixels, {\color{blue}with Qwen2.5-VL-7B-Instruct~\cite{qwen25vl} as the reader (\cref{tab:main}) on NVIDIA H200 GPUs}.

\paragraph{Statistical significance.}
\begin{list}{\textbullet}{\setlength{\leftmargin}{0.9em}\setlength{\labelwidth}{0.5em}\setlength{\labelsep}{0.4em}\setlength{\itemsep}{0pt}\setlength{\parsep}{0pt}\setlength{\topsep}{1pt}\setlength{\partopsep}{0pt}}
\item \emph{Paired differences.} Two runs are compared on the same questions at the same query time, so each question serves as its own control. Each difference, computed before rounding, gets a percentile 95\% interval from 10,000 bootstrap resamples of the questions (seed 0).
\item \emph{Reading rule.} A run is higher or lower than another when the interval excludes 0, and otherwise no difference is shown. We set this rule after the main test runs.
\item \emph{Single runs.} Each row of \cref{tab:main} and \cref{tab:test_controls} is one run on the test questions.
\item \emph{Ranking.} Ours ranks clips by the mix ($w{=}0.9$), but by speech alone in the DCR Sweep, in \cref{tab:test_controls} and where stated. Speech alone is not shown to differ from the mix in context or outside context.
\item \emph{Use of test questions.} Sec.~S7 states which design choices were made after test results were known, checks the overlap with development questions, gives each unrounded difference with its interval (Sec.~S4 for EgoLifeQA) and lists the six sets of comparisons fixed before their runs.
\end{list}
}

{\paragraph{Implementation details.}
{\color{blue}No language model chooses the stored frames.}
{\color{blue}In one pass over each stream, the \emph{novelty pass}, we compute} $\nu$ (\cref{eq:novelty}) with FluxMem's code and the reader's vision encoder and pixel cap.
{Since $\nu$ is local (\cref{sec:select}), this is equivalent to a streaming run.}
The window covers $W{=}256$\,s, FluxMem's released setting, which we keep untuned.
Clips last 30\,s, the unit of MERIT's memory~\cite{merit}{\color{blue}, and} each stores $k{=}6$ frames{\color{blue}. We retrieve} $K{=}9$ clips {\color{blue}per question and read} $m{=}2$ frames {\color{blue}of each}.
{\color{blue}We use SigLIP\,2}~\cite{siglip2} {\color{blue}for} the frame encoder $\phi$ and {\color{blue}the} text tower $\phi_{\mathrm{T}}${\color{blue}, which truncates questions to 64 tokens}. {\color{blue}The} line encoder $\psi$ is Qwen3-Embedding-4B~\cite{qwen3emb}, MERIT's embedder.
{The values of $k$, $K$ and $m$,} the novelty score, {the key mix}, eligibility at $\tau-W$ and video-only pruning are our own choices{\color{blue}, not taken from prior work}.
On TeleEgo, 1,189 of the 8,653 clips (13.7\%) have no speech line{, so {\color{blue}ranking by speech alone} excludes them}.
{Sec.~S1 lists every setting.}
}

\begin{table}[t]
\centering
\caption{{\textbf{{\color{blue}Ablations} (TeleEgo test).}
Accuracy (\%) {in context and outside context, 300\,s later}{\color{blue}.} {{\color{blue}Each} row removes the named parts from ours (Table~S1).}
{Every row {\color{blue}that ranks clips, ours included, does so} by speech alone, which {\color{blue}is not shown to differ from} the mix (Table~S8).
{\color{blue}Table~S8 gives the paired difference of ours from each row. Bold marks each column's highest accuracy}.}}}
\label{tab:test_controls}
\footnotesize
\setlength{\tabcolsep}{6pt}
\begin{tabular}{@{}l c c@{}}
\toprule
 & {in context} & {outside context} \\
\midrule
\oursrow\textbf{Ours} & 57.5 & \textbf{53.7} \\
{$-$ retrieved frames} & \textbf{58.6} & 52.1 \\
{$-$ speech ranking} & 56.2 & 50.1 \\
{$-$ window video} & {54.4} & {51.5} \\
{$-$ window video and lines} & {46.0} & {51.5} \\
{$-$ all frames (text only)} & {53.1} & {49.4} \\
\bottomrule
\end{tabular}
\end{table}
\begin{figure*}[t]
\centering
\begin{minipage}[t]{\columnwidth}
\vspace{0pt}
\centering
\includegraphics[width=\linewidth]{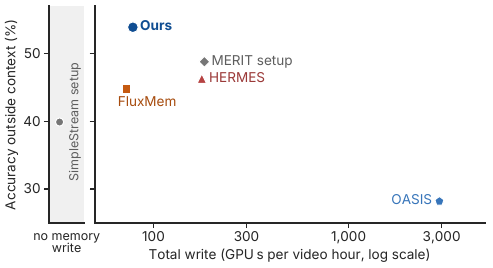}
\captionof{figure}{{\textbf{\paper against the other methods (TeleEgo test).}
{Accuracy outside context against the total write cost (Table~S3).
HERMES's cost is {\color{blue}that of} its streaming pass.}}}
\label{fig:compare}
\end{minipage}\hfill
\begin{minipage}[t]{\columnwidth}
\vspace{0pt}
\centering
\includegraphics[width=\linewidth]{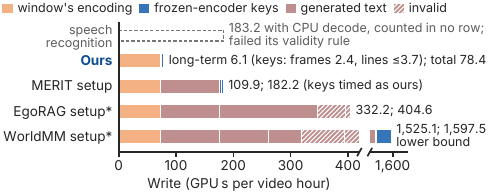}
\captionof{figure}{{\textbf{Write cost of each long-term memory by step} (one H200).
No row counts speech recognition (dashed {\color{blue}bar}).
$^\ast$Each release's pipeline {\color{blue}runs} on the MERIT setup's captions{\color{blue}.
Hatched steps are invalid by} the rule fixed before the run {\color{blue}(over 10\% of outputs empty, cut at the cap or unparsable, Table~S3)}.
{\color{blue}The WorldMM setup's cost, timed on} the first 4\,h of one stream, {\color{blue}is} a lower bound for {\color{blue}that span} and for longer streams.}}
\label{fig:writecost}
\end{minipage}
\end{figure*}

\subsection{TeleEgo}
{\paragraph{{\color{blue}The gain appears outside context.}}
{In \cref{tab:main}, {\color{blue}ours} answers 53.9\% outside context{\color{blue}, 9.1 points higher than} the window alone, FluxMem {\color{blue}(44.8\%,} \cref{fig:compare}).
In context{\color{blue}, when the evidence ends in the window,} no difference is shown ($-$0.0).
\Cref{fig:qualitative} shows one test question {\color{blue}asked twice}.}
}

\paragraph{How long the gain holds.}
The gain of ours over FluxMem holds at 300, 900, 3,000 and 10,000\,s {\color{blue}(\cref{fig:paradigm}(d))}.
{At the two longest delays, 3,000 and 10,000\,s, ours is 12.2 and 13.3 points {\color{blue}higher than} FluxMem{\color{blue}, and} the nine clips nearest the window {\color{blue}never hold the evidence}, unlike at 300\,s, the shortest delay (\cref{fig:keymix}).}

{\paragraph{{\color{blue}Robustness.}}
{\color{blue}The gain outside context holds for each of the five wearers (smallest +{7.0}; five intervals read together).}
{With {\color{blue}a second reader, Qwen3-VL-8B,} ours {\color{blue}ranked by speech alone} answers 59.6\% outside context{\color{blue}, 9.9 points higher than FluxMem's 49.7\%}.}
{With {\color{blue}our} own speech recognition in place of TeleEgo's verified {\color{blue}speech lines}, {\color{blue}ours ranked by speech alone} gains 6.4 points over the window alone outside context{.
In context, no difference is shown (+0.9).}
{{\color{blue}With this speech recognition, ours} is 4.4 points lower outside context and 9.0 lower in context {\color{blue}than with the verified speech lines}.}}
}{\paragraph{{\color{blue}Other streaming models.}}
{\color{blue}Ours is higher than HERMES} {by {3.5} points in context and {7.5} outside context}{\color{blue}, and higher than OASIS at the DCR Sweep's four delays}.
{{\color{blue}Given the same retrieved speech lines, ours ranked by speech alone is 3.3 points higher than the HERMES setup} outside context.}
{{\color{blue}Given these lines, it is 10.3 points higher than the OASIS setup} outside context, 3.9 on {\color{blue}OASIS's tagged answers and 8.6 when each reply is scored by its stated answer}.}
{{\color{blue}Outside context, ours ranked by speech alone is not shown to differ from} video-SALMONN S, an audio-visual model, on the questions it answers {\color{blue}(+0.7), nor from the video-SALMONN~S setup ($-$3.4)}.}
{Sec.~S7 also gives {\color{blue}the three setups given our speech lines} and every {\color{blue}method} on video-SALMONN S's questions.}
}

\subsection{{\color{blue}Ablation studies}}
\label{sec:ablation}
{\paragraph{{\color{blue}Outside context.}}
{\color{blue}Removing all frames costs the most (\cref{tab:test_controls}), as the window video and the retrieved frames together add 4.3 points beyond the text alone.}
{{\color{blue}The} window still adds 2.3 points {\color{blue}to the long-term memory as ours reads it}, and its video alone adds 2.3 (both higher).}
{\color{blue}The} gain {\color{blue}over FluxMem} is carried by the retrieved speech lines{, and the retrieved frames add 1.7 points (higher)}.
{By TeleEgo's modality label, ours is higher than FluxMem on the 1,237 visual-only questions (+4.7) and the 993 whose label names audio (+{14.5}).
The retrieved frames add 3.3 points on the former (higher), and on the latter no difference is shown ($-$0.4).}

\paragraph{{\color{blue}In context.}}
{\color{blue}The window adds the most, 11.6 points, and its video 3.1 (both higher).
The window video and the retrieved frames together add 4.4 points beyond the text alone.
No difference is shown for the retrieved frames ($-$1.1) or the speech ranking (+1.4).}

\paragraph{{\color{blue}The long-term memory.}}
{{\color{blue}Outside context, the speech ranking} adds 3.6 points} over {\color{blue}reading} nine eligible past clips evenly spaced by position at the same read budget.
{{\color{blue}With every speech line removed,} {the mix reduces to the frame key} and ours is still higher than FluxMem (+1.6).
This gain is 3.0 points on the visual-only questions, and {\color{blue}on those whose label names audio,} no difference is shown ($-$0.1).}
{\color{blue}In a post hoc split}, {\color{blue}ours ranked by speech alone gains 18.0 points} over FluxMem outside context on the 852 test questions with a {retrieval} {\color{blue}hit, where one of the nine clips overlaps the evidence's first 30\,s,} and {\color{blue}3.3} on the other 1,379 (FluxMem {\color{blue}48.6\% and} 42.5\%).
{In the DCR Sweep{\color{blue}, ours scores} 67 to 68\% on hits at every delay, and on misses 47.7\% at 300\,s and 43.4\% at 10,000\,s.}
}

{\subsection{EgoLifeQA}
\label{sec:egolife}
\leavevmode{\color{blue}With} every setting {\color{blue}carried over from} TeleEgo (Sec.~S4){\color{blue}, ours is 7.2 points higher than FluxMem and the mix is 2.4 higher than speech alone, both comparisons fixed before the runs.}
EgoLifeQA~\cite{egolife} asks 500 questions over 52\,h of one wearer's week{\color{blue}, each streamed up to its official query time, after its evidence has left the window}.
{\color{blue}In \cref{tab:egolife}, HERMES and the Time-R1 setup~\cite{timer1} are also lower than ours}.}\begin{table}[t]
\centering
\caption{{\textbf{EgoLifeQA{\color{blue}.}} {\color{blue}Accuracy (\%) on all 500 questions}, one run each with our reader and {\color{blue}our own} speech recognition (Tables~S2, S5). {\color{blue}Long-term memory only (no window) ranks by speech alone.}}}
\label{tab:egolife}
\footnotesize
\setlength{\tabcolsep}{3.5pt}
\begin{tabular}{@{}c c c c c c@{}}
\toprule
SimpleStream & HERMES & Time-R1 & FluxMem & Long-term & \textbf{Ours} \\
setup & & setup & & memory only & \\
\midrule
34.2 & 35.4 & 36.4 & 37.4 & 41.2 & {\textbf{44.6}} \\
\bottomrule
\end{tabular}
\end{table}

{\subsection{Efficiency}
\label{sec:efficiency}
\paragraph{Write cost.}
{{\color{blue}Captioning} every clip (the MERIT setup){\color{blue}, timed on 200 clips,} costs 18.1 times our long-term write at batch 1 and 6.4 times at batch 32.}
{Our long-term write generates no text: its keys add 6.1\,GPU\,s per video hour to the window's encoding.}
{\Cref{fig:writecost} splits each long-term memory's write by step.}
{Each write cost is {\color{blue}a step's median wall-clock time} per {\color{blue}video hour}, resizing and tokenisation included, at batch 1 unless stated.}
{The reader, which runs only at {\color{blue}question time}, {\color{blue}and speech recognition, which every row shares, are} not counted.}
{\color{blue}The total write cost (\cref{fig:compare}) adds the window's encoding (the vision encoder and TAS on every frame, the only step timed with frame decoding), which a streaming FluxMem pays as frames arrive.}
{{With the window's encoding on both sides, the ratios are 2.3 and 1.2.
{With speech recognition {\color{blue}instead} on both sides, they are 1.5 and 1.9, though that step failed its validity rule.}
{\color{blue}That rule, fixed before the run, lets only clips without sound return no text, yet 27 of 200 did, only 3 of them without sound.}

\paragraph{Read cost.}
At {\color{blue}question time}, reading the long-term memory {\color{blue}ranked by speech alone} adds 0.8\,s (medians over the test records) and 3.1\,GiB of peak memory to {\color{blue}the window alone}.
}

\paragraph{Captions against speech and frames.}
{Replacing} the speech key with a caption key written from frames alone lowers accuracy by 5.0 points outside context{\color{blue}, and in context no difference is shown ($-$0.7)}.
{{\color{blue}Here, ours ranks by speech alone, and} the MERIT setup {\color{blue}differs from it in the ranking key and the set of ranked clips}.}
{\color{blue}Captions shown to the reader in place of the retrieved frames lower accuracy outside context by 2.1 points, at 6.4 to 18 times the write cost.}
{Reading text alone, the EgoRAG setup answers 47.0\% outside context in each stream's first 3\,h, below ours (61.9\%) and FluxMem (51.5\%).}
}
}

{\subsection{Key mixing}
\label{sec:keymixing}
\begin{figure}[t]
\centering
\includegraphics[width=\columnwidth]{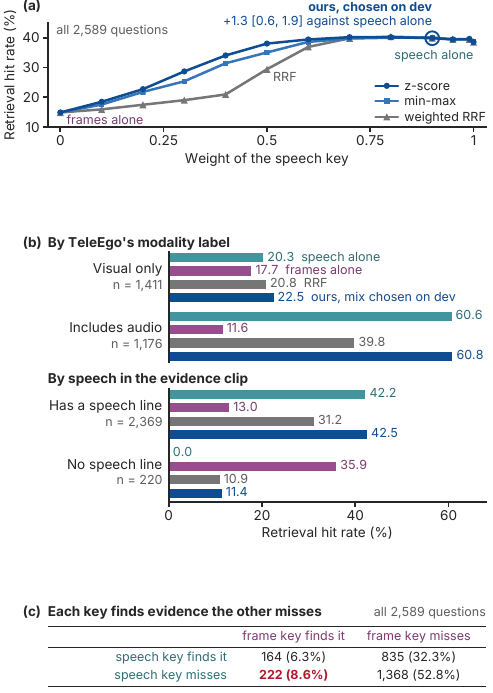}
\caption{{\textbf{Mixing the two keys} (TeleEgo test, {\color{blue}all 2,589 questions,} open-ended included, retrieval only).
(a) {\color{blue}Retrieval hit rate outside context, 300\,s later,} against $w$ in \cref{eq:score}.
{\color{blue}The evidence then} lies just before the window, so the nine clips nearest the window {\color{blue}hit about 72 to 75\% by design and are not a baseline}.
{\color{blue}Circle: ours ($w{=}0.9$) minus speech alone} [95\% interval]{\color{blue}.} Table~S11 gives {\color{blue}all intervals}.
(b) The same {\color{blue}rate by modality label and by whether the evidence clip has a speech line. With no speech line, speech alone hits 0.0\%, frames alone 35.9\% and the mix 11.4\%.}
(c) {Questions by whether the speech key's and the frame key's top nine hold the evidence clip, in red those that only the frame key finds.}}}
\label{fig:keymix}
\end{figure}
{\leavevmode{\color{blue}Outside context,}
{\color{blue}the retrieval hit rate on the test questions is 1.3 points higher with the mix chosen on the development questions ($w{=}0.9$) than with speech alone {\color{blue}(\cref{fig:keymix})}, and lower with every mix that weights the frames above the speech.}
{{\color{blue}In answer accuracy,} the mix {\color{blue}is not shown to differ from} speech alone on TeleEgo {\color{blue}in context or outside context} (\cref{sec:setup}), and on EgoLifeQA it is 2.4 points higher than speech alone (\cref{sec:egolife}).}
{Only the frame key reaches evidence clips without a speech line, and each key {\color{blue}finds} evidence the other misses{\color{blue}, as} \cref{fig:keymix}{\color{blue}(b, c)} {\color{blue}shows for retrieval only on TeleEgo}.}
{\color{blue}With one weight for every question, the mix retrieves the evidence clip for 42.5\% of the questions whose clip has a speech line, against 13.0\% for frames alone, but for 11.4\% of those whose clip has no speech line, against 35.9\%.}
{\color{blue}In \cref{fig:keymix}(c), frames alone retrieve 222 evidence clips that speech alone misses, so picking the better key for each question would reach 47.2\% (all but the 52.8\% both keys miss), against 39.9\% for the mix.}
}
}
 \section{Conclusion}
\label{sec:conclusion}
\leavevmode{{We advance question answering over long egocentric streams by introducing \paper, which writes its memory without captioning any clip and still answers questions about events that left its streaming window hours earlier.
Its caption-free long-term memory stores each departing clip's speech lines and pruning-selected frames under frozen-encoder keys, and one model call reads the retrieved clips with the window.
On TeleEgo, \paper matches the window alone in context and gains 9.1 points outside context.
On EgoLifeQA's week-long stream, with every setting carried over, it improves over the window alone by 7.2 points.
With speech recognition as a front end shared by every method, writing this memory takes 84 to 94\% less GPU time than captioning every clip, and ranking clips by speech scores 5.0 points above ranking them by captions.
Given transcribed speech, a cheap memory write lets a streaming model keep hours of egocentric video and interpret past clips only when a question asks.}}

 \iftoggle{cvprfinal}{\section*{Acknowledgements}
{\color{blue}The successful completion of this research was made possible by the academic resources and advanced research infrastructure provided by the National Center for High-Performance Computing, National Institutes of Applied Research (NIAR), Taiwan.
We gratefully acknowledge their invaluable support.}
}{}
\section*{LLM Usage Statement}
Claude (Anthropic), used through the Claude Code agent under the authors' direction, wrote and reviewed the experiment code, ran and monitored the experiments, and computed the statistics.
{It also wrote the code that draws the figures, and drafted the text of this paper and its supplementary.}
{\color{blue}Codex (OpenAI) and Gemini (Google) reviewed the text for readability and proposed rewrites, which were checked against the results before use. The authors independently verified the experimental results, statistical analyses, and scientific claims, and take full responsibility for the content of this work.}
 {
    \small
    \bibliographystyle{ieeenat_fullname}

\begin{thebibliography}{48}
\providecommand{\natexlab}[1]{#1}
\providecommand{\url}[1]{\texttt{#1}}
\expandafter\ifx\csname urlstyle\endcsname\relax
  \providecommand{\doi}[1]{doi: #1}\else
  \providecommand{\doi}{doi: \begingroup \urlstyle{rm}\Url}\fi

\bibitem[Anwar et~al.(2025)Anwar, Welsh, Biswas, Pouya, and Chang]{remembr}
Abrar Anwar, John Welsh, Joydeep Biswas, Soha Pouya, and Yan Chang.
\newblock {ReMEmbR}: Building and reasoning over long-horizon spatio-temporal
  memory for robot navigation.
\newblock In \emph{ICRA}, 2025.

\bibitem[Arefeen et~al.(2024)Arefeen, Debnath, Uddin, and Chakradhar]{irag}
Md~Adnan Arefeen, Biplob Debnath, Md~Yusuf~Sarwar Uddin, and Srimat Chakradhar.
\newblock {iRAG}: Advancing {RAG} for videos with an incremental approach.
\newblock In \emph{CIKM}, 2024.

\bibitem[Ataallah et~al.(2024)Ataallah, Shen, Abdelrahman, Sleiman, Zhuge,
  Ding, Zhu, Schmidhuber, and Elhoseiny]{goldfish}
Kirolos Ataallah, Xiaoqian Shen, Eslam Abdelrahman, Essam Sleiman, Mingchen
  Zhuge, Jian Ding, Deyao Zhu, J{\"u}rgen Schmidhuber, and Mohamed Elhoseiny.
\newblock Goldfish: Vision-language understanding of arbitrarily long videos.
\newblock In \emph{ECCV}, 2024.

\bibitem[Bai et~al.(2025)Bai, Chen, Liu, Wang, Ge, Song, Dang, Wang, Wang,
  Tang, Zhong, Zhu, Yang, Li, Wan, Wang, Ding, Fu, Xu, Ye, Zhang, Xie, Cheng,
  Zhang, Yang, Xu, and Lin]{qwen25vl}
Shuai Bai, Keqin Chen, Xuejing Liu, Jialin Wang, Wenbin Ge, Sibo Song, Kai
  Dang, Peng Wang, Shijie Wang, Jun Tang, Humen Zhong, Yuanzhi Zhu, Mingkun
  Yang, Zhaohai Li, Jianqiang Wan, Pengfei Wang, Wei Ding, Zheren Fu, Yiheng
  Xu, Jiabo Ye, Xi Zhang, Tianbao Xie, Zesen Cheng, Hang Zhang, Zhibo Yang,
  Haiyang Xu, and Junyang Lin.
\newblock {Qwen2.5-VL} technical report.
\newblock \emph{arXiv:2502.13923}, 2025.

\bibitem[Cai et~al.(2026)Cai, Zhang, Huang, Xie, Gao, Deng, Xu, Song, and
  Zhang]{cfd}
Weitong Cai, Hang Zhang, Yukai Huang, Yiqiao Xie, Shan Gao, Jiankang Deng,
  Songcen Xu, Jifei Song, and Zhensong Zhang.
\newblock Caption-once, frames-on-demand: Visual-need routing for budget-aware
  agentic long video understanding.
\newblock In \emph{EMNLP}, 2026.

\bibitem[Chandrasegaran et~al.(2024)Chandrasegaran, Gupta, Hadzic, Kota, He,
  Eyzaguirre, Durante, Li, Wu, and Fei-Fei]{hourvideo}
Keshigeyan Chandrasegaran, Agrim Gupta, Lea~M. Hadzic, Taran Kota, Jimming He,
  Cristobal Eyzaguirre, Zane Durante, Manling Li, Jiajun Wu, and Li Fei-Fei.
\newblock {HourVideo}: 1-hour video-language understanding.
\newblock In \emph{NeurIPS Datasets and Benchmarks}, 2024.

\bibitem[Chen et~al.(2026)Chen, Yeh, Yang, Chen, and Lai]{chen2026reactvau}
Chia-Hui Chen, Shih-Ying Yeh, Fu-En Yang, Min-Hung Chen, and Shang-Hong Lai.
\newblock Reactvau: A slow-fast decoupled framework for streaming video anomaly
  understanding.
\newblock In \emph{ECCV}, 2026.

\bibitem[Chen et~al.(2024)Chen, Lv, Wu, Lin, Song, Gao, Liu, Gao, Mao, and
  Shou]{videollmonline}
Joya Chen, Zhaoyang Lv, Shiwei Wu, Kevin~Qinghong Lin, Chenan Song, Difei Gao,
  Jia-Wei Liu, Ziteng Gao, Dongxing Mao, and Mike~Zheng Shou.
\newblock {VideoLLM-online}: Online video large language model for streaming
  video.
\newblock In \emph{CVPR}, 2024.

\bibitem[Choi et~al.(2026)Choi, Yoo, Lee, Kang, and Kim]{merit}
Yeeun Choi, Youngbeom Yoo, Joon-Young Lee, Hyolim Kang, and Seon~Joo Kim.
\newblock Keep it simple: Multi-key episodic memory retrieval for ultra-long
  video understanding.
\newblock In \emph{ECCV}, 2026.

\bibitem[Di et~al.(2025)Di, Yu, Zhang, Li, Zhong, Cheng, Li, He, Shu, and
  Jiang]{rekv}
Shangzhe Di, Zhelun Yu, Guanghao Zhang, Haoyuan Li, Tao Zhong, Hao Cheng, Bolin
  Li, Wanggui He, Fangxun Shu, and Hao Jiang.
\newblock Streaming video question-answering with in-context video {KV}-cache
  retrieval.
\newblock In \emph{ICLR}, 2025.

\bibitem[Grauman et~al.(2022)Grauman, Westbury, Byrne, Chavis, Furnari,
  Girdhar, Hamburger, Jiang, Liu, Liu, Martin, Nagarajan, Radosavovic,
  Ramakrishnan, Ryan, Sharma, Wray, Xu, Xu, Zhao, Bansal, Batra, Cartillier,
  Crane, Do, Doulaty, Erapalli, Feichtenhofer, Fragomeni, Fu, Gebreselasie,
  Gonz{\'a}lez, Hillis, Huang, Huang, Jia, Khoo, Kol{\'a}{\v{r}}, Kottur,
  Kumar, Landini, Li, Li, Li, Mangalam, Modhugu, Munro, Murrell, Nishiyasu,
  Price, Ruiz, Ramazanova, Sari, Somasundaram, Southerland, Sugano, Tao, Vo,
  Wang, Wu, Yagi, Zhao, Zhu, Arbel{\'a}ez, Crandall, Damen, Farinella, Fuegen,
  Ghanem, Ithapu, Jawahar, Joo, Kitani, Li, Newcombe, Oliva, Park, Rehg, Sato,
  Shi, Shou, Torralba, Torresani, Yan, and Malik]{ego4d}
Kristen Grauman, Andrew Westbury, Eugene Byrne, Zachary Chavis, Antonino
  Furnari, Rohit Girdhar, Jackson Hamburger, Hao Jiang, Miao Liu, Xingyu Liu,
  Miguel Martin, Tushar Nagarajan, Ilija Radosavovic, Santhosh~Kumar
  Ramakrishnan, Fiona Ryan, Jayant Sharma, Michael Wray, Mengmeng Xu,
  Eric~Zhongcong Xu, Chen Zhao, Siddhant Bansal, Dhruv Batra, Vincent
  Cartillier, Sean Crane, Tien Do, Morrie Doulaty, Akshay Erapalli, Christoph
  Feichtenhofer, Adriano Fragomeni, Qichen Fu, Abrham Gebreselasie, Cristina
  Gonz{\'a}lez, James Hillis, Xuhua Huang, Yifei Huang, Wenqi Jia, Weslie Khoo,
  J{\'a}chym Kol{\'a}{\v{r}}, Satwik Kottur, Anurag Kumar, Federico Landini,
  Chao Li, Yanghao Li, Zhenqiang Li, Karttikeya Mangalam, Raghava Modhugu,
  Jonathan Munro, Tullie Murrell, Takumi Nishiyasu, Will Price, Paola Ruiz,
  Merey Ramazanova, Leda Sari, Kiran Somasundaram, Audrey Southerland, Yusuke
  Sugano, Ruijie Tao, Minh Vo, Yuchen Wang, Xindi Wu, Takuma Yagi, Ziwei Zhao,
  Yunyi Zhu, Pablo Arbel{\'a}ez, David Crandall, Dima Damen, Giovanni~Maria
  Farinella, Christian Fuegen, Bernard Ghanem, Vamsi~Krishna Ithapu, C.~V.
  Jawahar, Hanbyul Joo, Kris Kitani, Haizhou Li, Richard Newcombe, Aude Oliva,
  Hyun~Soo Park, James~M. Rehg, Yoichi Sato, Jianbo Shi, Mike~Zheng Shou,
  Antonio Torralba, Lorenzo Torresani, Mingfei Yan, and Jitendra Malik.
\newblock {Ego4D}: Around the world in 3,000 hours of egocentric video.
\newblock In \emph{CVPR}, 2022.

\bibitem[He et~al.(2024)He, Li, Jang, Jia, Cao, Shah, Shrivastava, and
  Lim]{malmm}
Bo He, Hengduo Li, Young~Kyun Jang, Menglin Jia, Xuefei Cao, Ashish Shah,
  Abhinav Shrivastava, and Ser-Nam Lim.
\newblock {MA-LMM}: Memory-augmented large multimodal model for long-term video
  understanding.
\newblock In \emph{CVPR}, 2024.

\bibitem[Hsieh et~al.(2018)Hsieh, Ananthanarayanan, Bodik, Venkataraman, Bahl,
  Philipose, Gibbons, and Mutlu]{focus}
Kevin Hsieh, Ganesh Ananthanarayanan, Peter Bodik, Shivaram Venkataraman,
  Paramvir Bahl, Matthai Philipose, Phillip~B. Gibbons, and Onur Mutlu.
\newblock Focus: Querying large video datasets with low latency and low cost.
\newblock In \emph{OSDI}, 2018.

\bibitem[Huang et~al.(2025)Huang, Li, Li, Wang, Zeng, Liang, Wu, Chen, Li, and
  Wang]{videochatonline}
Zhenpeng Huang, Xinhao Li, Jiaqi Li, Jing Wang, Xiangyu Zeng, Cheng Liang, Tao
  Wu, Xi Chen, Liang Li, and Limin Wang.
\newblock Online video understanding: {OVBench} and {VideoChat-Online}.
\newblock In \emph{CVPR}, 2025.

\bibitem[Jiang et~al.(2026)Jiang, Zhao, Xiao, Zhang, Wang, Ma, Li, Wang, Gong,
  and Camps]{dhsm}
Xinru Jiang, Lin Zhao, Xi Xiao, Yunbei Zhang, Janet Wang, Chenrui Ma, Haolin
  Li, Yanzhi Wang, Yifan Gong, and Octavia Camps.
\newblock Dynamic hub-and-spoke memory for streaming video understanding.
\newblock In \emph{Findings of EMNLP}, 2026.

\bibitem[Kim et~al.(2025)Kim, Shim, Choi, and Chang]{infinipotv}
Minsoo Kim, Kyuhong Shim, Jungwook Choi, and Simyung Chang.
\newblock {InfiniPot-V}: Memory-constrained {KV} cache compression for
  streaming video understanding.
\newblock In \emph{NeurIPS}, 2025.

\bibitem[Li et~al.(2025)Li, Hu, Shao, Shen, and Nie]{lionfs}
Wei Li, Bing Hu, Rui Shao, Leyang Shen, and Liqiang Nie.
\newblock {LION-FS}: Fast \& slow video-language thinker as online video
  assistant.
\newblock In \emph{CVPR}, 2025.

\bibitem[Liang et~al.(2026)Liang, Li, Chen, Zhang, Lu, and Li]{oasis}
Zhijia Liang, Jiaming Li, Weikai Chen, Yanhao Zhang, Haonan Lu, and Guanbin Li.
\newblock {OASIS}: On-demand hierarchical event memory for streaming video
  reasoning.
\newblock In \emph{CVPR}, 2026.

\bibitem[Lin et~al.(2026)Lin, Zhang, Wang, Ye, Fu, Liu, Li, and Chen]{hippomm}
Yueqian Lin, Jingyang Zhang, Qinsi Wang, Hancheng Ye, Yuzhe Fu, Yudong Liu,
  Hai~Helen Li, and Yiran Chen.
\newblock {HippoMM}: Hippocampal-inspired multimodal memory for long
  audiovisual event understanding.
\newblock In \emph{CVPR Findings}, 2026.

\bibitem[Long et~al.(2026)Long, He, Ye, Pan, Lin, Li, Zhao, and Li]{m3agent}
Lin Long, Yichen He, Wentao Ye, Yiyuan Pan, Yuan Lin, Hang Li, Junbo Zhao, and
  Wei Li.
\newblock Seeing, listening, remembering, and reasoning: A multimodal agent
  with long-term memory.
\newblock In \emph{ICLR}, 2026.

\bibitem[Luo et~al.(2025)Luo, Zheng, Li, Yin, Lin, Fu, Huang, Ji, Chao, Luo,
  and Ji]{videorag}
Yongdong Luo, Xiawu Zheng, Guilin Li, Shukang Yin, Haojia Lin, Chaoyou Fu,
  Jinfa Huang, Jiayi Ji, Fei Chao, Jiebo Luo, and Rongrong Ji.
\newblock {Video-RAG}: Visually-aligned retrieval-augmented long video
  comprehension.
\newblock In \emph{NeurIPS}, 2025.

\bibitem[Niu et~al.(2025)Niu, Li, Miao, Ge, Zhou, He, Dong, Duan, Ding, Qian,
  Zhang, Zang, Cao, He, and Wang]{ovobench}
Junbo Niu, Yifei Li, Ziyang Miao, Chunjiang Ge, Yuanhang Zhou, Qihao He, Xiaoyi
  Dong, Haodong Duan, Shuangrui Ding, Rui Qian, Pan Zhang, Yuhang Zang, Yuhang
  Cao, Conghui He, and Jiaqi Wang.
\newblock {OVO-Bench}: How far is your video-{LLMs} from real-world online
  video understanding?
\newblock In \emph{CVPR}, 2025.

\bibitem[Qian et~al.(2024)Qian, Dong, Zhang, Zang, Ding, Lin, and
  Wang]{videostreaming}
Rui Qian, Xiaoyi Dong, Pan Zhang, Yuhang Zang, Shuangrui Ding, Dahua Lin, and
  Jiaqi Wang.
\newblock Streaming long video understanding with large language models.
\newblock In \emph{NeurIPS}, 2024.

\bibitem[Qian et~al.(2025)Qian, Ding, Dong, Zhang, Zang, Cao, Lin, and
  Wang]{dispider}
Rui Qian, Shuangrui Ding, Xiaoyi Dong, Pan Zhang, Yuhang Zang, Yuhang Cao,
  Dahua Lin, and Jiaqi Wang.
\newblock {Dispider}: Enabling video {LLMs} with active real-time interaction
  via disentangled perception, decision, and reaction.
\newblock In \emph{CVPR}, 2025.

\bibitem[Ren et~al.(2026)Ren, Xu, Xia, Wang, Yin, and Huang]{videoragkdd}
Xubin Ren, Lingrui Xu, Long Xia, Shuaiqiang Wang, Dawei Yin, and Chao Huang.
\newblock {VideoRAG}: Retrieval-augmented generation with extreme long-context
  videos.
\newblock In \emph{KDD}, 2026.

\bibitem[Shen et~al.(2026)Shen, Tian, Yang, and Liu]{simplestream}
Yujiao Shen, Shulin Tian, Jingkang Yang, and Ziwei Liu.
\newblock A simple baseline for streaming video understanding.
\newblock \emph{arXiv:2604.02317}, 2026.

\bibitem[Song et~al.(2024)Song, Chai, Wang, Zhang, Zhou, Wu, Chi, Guo, Ye,
  Zhang, Lu, Hwang, and Wang]{moviechat}
Enxin Song, Wenhao Chai, Guanhong Wang, Yucheng Zhang, Haoyang Zhou, Feiyang
  Wu, Haozhe Chi, Xun Guo, Tian Ye, Yanting Zhang, Yan Lu, Jenq-Neng Hwang, and
  Gaoang Wang.
\newblock {MovieChat}: From dense token to sparse memory for long video
  understanding.
\newblock In \emph{CVPR}, 2024.

\bibitem[Sun et~al.(2026)Sun, Li, Wu, Yang, Li, Ma, and Zhang]{salmonns}
Guangzhi Sun, Yixuan Li, Xiaodong Wu, Yudong Yang, Wei Li, Zejun Ma, and Chao
  Zhang.
\newblock video-{SALMONN} {S}: Memory-enhanced streaming audio-visual {LLM}.
\newblock In \emph{ICML}, 2026.

\bibitem[Tang et~al.(2025)Tang, Qiu, Xie, Tian, Jiao, and Ye]{aks}
Xi Tang, Jihao Qiu, Lingxi Xie, Yunjie Tian, Jianbin Jiao, and Qixiang Ye.
\newblock Adaptive keyframe sampling for long video understanding.
\newblock In \emph{CVPR}, 2025.

\bibitem[Tang et~al.(2026)Tang, Zhang, Qin, Yu, Qiu, Gou, Xiong, Lin, Rajmohan,
  Zhang, and Wu]{egomemory}
Yuanmin Tang, Jue Zhang, Xiaoting Qin, Jing Yu, Meikang Qiu, Gaopeng Gou, Gang
  Xiong, Qingwei Lin, Saravan Rajmohan, Dongmei Zhang, and Qi Wu.
\newblock {EgoMemory}: Memory-augmented personalized retrieval for long-context
  egocentric video.
\newblock In \emph{Findings of ACL}, 2026.

\bibitem[Tschannen et~al.(2025)Tschannen, Gritsenko, Wang, Naeem,
  Alabdulmohsin, Parthasarathy, Evans, Beyer, Xia, Mustafa, H{\'e}naff,
  Harmsen, Steiner, and Zhai]{siglip2}
Michael Tschannen, Alexey Gritsenko, Xiao Wang, Muhammad~Ferjad Naeem, Ibrahim
  Alabdulmohsin, Nikhil Parthasarathy, Talfan Evans, Lucas Beyer, Ye Xia, Basil
  Mustafa, Olivier H{\'e}naff, Jeremiah Harmsen, Andreas Steiner, and Xiaohua
  Zhai.
\newblock {SigLIP 2}: Multilingual vision-language encoders with improved
  semantic understanding, localization, and dense features.
\newblock \emph{arXiv:2502.14786}, 2025.

\bibitem[Wang et~al.(2024)Wang, Zhang, Zohar, and Yeung-Levy]{videoagent}
Xiaohan Wang, Yuhui Zhang, Orr Zohar, and Serena Yeung-Levy.
\newblock {VideoAgent}: Long-form video understanding with large language model
  as agent.
\newblock In \emph{ECCV}, 2024.

\bibitem[Wang et~al.(2025{\natexlab{a}})Wang, Wang, Xu, Du, Lin, Xiao, Yue, Ju,
  Zhang, Yang, Fang, He, Luo, Wang, Lin, Luan, and Jin]{timer1}
Ye Wang, Ziheng Wang, Boshen Xu, Yang Du, Kejun Lin, Zihan Xiao, Zihao Yue,
  Jianzhong Ju, Liang Zhang, Dingyi Yang, Xiangnan Fang, Zewen He, Zhenbo Luo,
  Wenxuan Wang, Junqi Lin, Jian Luan, and Qin Jin.
\newblock {Time-R1}: Post-training large vision language model for temporal
  video grounding.
\newblock In \emph{NeurIPS}, 2025{\natexlab{a}}.

\bibitem[Wang et~al.(2025{\natexlab{b}})Wang, Yu, Stengel-Eskin, Yoon, Cheng,
  Bertasius, and Bansal]{videotree}
Ziyang Wang, Shoubin Yu, Elias Stengel-Eskin, Jaehong Yoon, Feng Cheng, Gedas
  Bertasius, and Mohit Bansal.
\newblock {VideoTree}: Adaptive tree-based video representation for {LLM}
  reasoning on long videos.
\newblock In \emph{CVPR}, 2025{\natexlab{b}}.

\bibitem[Wang et~al.(2026)Wang, Zhou, Wang, Li, Xiong, Savarese, Bansal, Ryoo,
  and Niebles]{avp}
Ziyang Wang, Honglu Zhou, Shijie Wang, Junnan Li, Caiming Xiong, Silvio
  Savarese, Mohit Bansal, Michael~S. Ryoo, and Juan~Carlos Niebles.
\newblock Active video perception: Iterative evidence seeking for agentic long
  video understanding.
\newblock In \emph{CVPR Findings}, 2026.

\bibitem[Wen et~al.(2026)Wen, Wang, Zhang, Huang, and Wu]{wen2026eventmemagent}
Siwei Wen, Zhangcheng Wang, Xingjian Zhang, Lei Huang, and Wenjun Wu.
\newblock Eventmemagent: Hierarchical event-centric memory for online video
  understanding with adaptive tool use.
\newblock In \emph{ECCV}, 2026.

\bibitem[Xiao et~al.(2026)Xiao, Chen, Sun, Yang, and Yao]{mukv}
Junbin Xiao, Jiajun Chen, Tianxiang Sun, Xun Yang, and Angela Yao.
\newblock {MuKV}: Multi-grained {KV} cache compression for long streaming video
  question-answering.
\newblock In \emph{CVPR}, 2026.

\bibitem[Xie et~al.(2026)Xie, He, Wang, Zheng, Ye, and Wu]{fluxmem}
Yiweng Xie, Bo He, Junke Wang, Xiangyu Zheng, Ziyi Ye, and Zuxuan Wu.
\newblock {FluxMem}: Adaptive hierarchical memory for streaming video
  understanding.
\newblock In \emph{CVPR}, 2026.

\bibitem[Xiong et~al.(2025)Xiong, Yang, Yu, Zhuge, Zhang, Zhu, and
  Lu]{streamchat}
Haomiao Xiong, Zongxin Yang, Jiazuo Yu, Yunzhi Zhuge, Lu Zhang, Jiawen Zhu, and
  Huchuan Lu.
\newblock Streaming video understanding and multi-round interaction with
  memory-enhanced knowledge.
\newblock In \emph{ICLR}, 2025.

\bibitem[Yan et~al.(2025)Yan, Ren, Liu, Xu, Wang, Wang, Zhong, Wang, Zhang,
  Chen, Sun, Luo, Zhang, Sun, Zhang, and Li]{teleego}
Jiaqi Yan, Ruilong Ren, Jingren Liu, Shuning Xu, Ling Wang, Yiheng Wang, Xinlin
  Zhong, Yun Wang, Long Zhang, Xiangyu Chen, Changzhi Sun, Jixiang Luo, Dell
  Zhang, Hao Sun, Chi Zhang, and Xuelong Li.
\newblock {TeleEgo}: Benchmarking egocentric {AI} assistants in the wild.
\newblock \emph{arXiv:2510.23981}, 2025.

\bibitem[Yang et~al.(2025)Yang, Liu, Guo, Dong, Zhang, Zhang, Wang, Zhou, Xie,
  Wang, Ouyang, Lin, Cominelli, Cai, Li, Zhang, Zhang, Hong, Widmer, Gringoli,
  Yang, and Liu]{egolife}
Jingkang Yang, Shuai Liu, Hongming Guo, Yuhao Dong, Xiamengwei Zhang, Sicheng
  Zhang, Pengyun Wang, Zitang Zhou, Binzhu Xie, Ziyue Wang, Bei Ouyang, Zhengyu
  Lin, Marco Cominelli, Zhongang Cai, Bo Li, Yuanhan Zhang, Peiyuan Zhang,
  Fangzhou Hong, Joerg Widmer, Francesco Gringoli, Lei Yang, and Ziwei Liu.
\newblock {EgoLife}: Towards egocentric life assistant.
\newblock In \emph{CVPR}, 2025.

\bibitem[Yao et~al.(2025)Yao, Li, Wei, Li, Ren, Liu, Ouyang, Wang, Li, Li,
  Kong, Liu, Zhang, and Sun]{timechatonline}
Linli Yao, Yicheng Li, Yuancheng Wei, Lei Li, Shuhuai Ren, Yuanxin Liu, Kun
  Ouyang, Lean Wang, Shicheng Li, Sida Li, Lingpeng Kong, Qi Liu, Yuanxing
  Zhang, and Xu Sun.
\newblock {TimeChat-Online}: 80\% visual tokens are naturally redundant in
  streaming videos.
\newblock In \emph{ACM MM}, 2025.

\bibitem[Yeo et~al.(2026)Yeo, Kim, Yoon, and Hwang]{worldmm}
Woongyeong Yeo, Kangsan Kim, Jaehong Yoon, and Sung~Ju Hwang.
\newblock {WorldMM}: Dynamic multimodal memory agent for long video reasoning.
\newblock In \emph{CVPR}, 2026.

\bibitem[Zeng et~al.(2025)Zeng, Qiu, Zhang, Li, Wang, Li, Yan, Tian, Tian,
  Zhao, Wang, and Wang]{streamforest}
Xiangyu Zeng, Kefan Qiu, Qingyu Zhang, Xinhao Li, Jing Wang, Jiaxin Li, Ziang
  Yan, Kun Tian, Meng Tian, Xinhai Zhao, Yi Wang, and Limin Wang.
\newblock {StreamForest}: Efficient online video understanding with persistent
  event memory.
\newblock In \emph{NeurIPS}, 2025.

\bibitem[Zhang et~al.(2024)Zhang, Lu, Islam, Wang, Yu, Bansal, and
  Bertasius]{llovi}
Ce Zhang, Taixi Lu, Md~Mohaiminul Islam, Ziyang Wang, Shoubin Yu, Mohit Bansal,
  and Gedas Bertasius.
\newblock A simple {LLM} framework for long-range video question-answering.
\newblock In \emph{EMNLP}, 2024.

\bibitem[Zhang et~al.(2025{\natexlab{a}})Zhang, Wang, Tang, Liu, Feng, and
  Jin]{flashvstream}
Haoji Zhang, Yiqin Wang, Yansong Tang, Yong Liu, Jiashi Feng, and Xiaojie Jin.
\newblock {Flash-VStream}: Efficient real-time understanding for long video
  streams.
\newblock In \emph{ICCV}, 2025{\natexlab{a}}.

\bibitem[Zhang et~al.(2026)Zhang, Yang, Fu, Ng, and Qiu]{hermes}
Haowei Zhang, Shudong Yang, Jinlan Fu, See-Kiong Ng, and Xipeng Qiu.
\newblock {HERMES}: {KV} cache as hierarchical memory for efficient streaming
  video understanding.
\newblock In \emph{ACL}, 2026.

\bibitem[Zhang et~al.(2025{\natexlab{b}})Zhang, Li, Long, Zhang, Lin, Yang,
  Xie, Yang, Liu, Lin, Huang, and Zhou]{qwen3emb}
Yanzhao Zhang, Mingxin Li, Dingkun Long, Xin Zhang, Huan Lin, Baosong Yang,
  Pengjun Xie, An Yang, Dayiheng Liu, Junyang Lin, Fei Huang, and Jingren Zhou.
\newblock {Qwen3 Embedding}: Advancing text embedding and reranking through
  foundation models.
\newblock \emph{arXiv:2506.05176}, 2025{\natexlab{b}}.

\end{thebibliography}

}

\end{document}